%% file: main.tex
\documentclass[letterpaper,twocolumn,10pt]{article}
\usepackage{paper}

\usepackage{tikz}
\usepackage{amsmath}
\usepackage{amssymb}
\usepackage{booktabs}
\usepackage{multirow}
\usepackage{makecell}
\usepackage{amsmath}

\begin{document}

\date{}

\title{\Large \bf Deanonymizing Blockchain RPC Users via Transaction Behavior Patterns}

\author{
{\normalfont
Huilin Li$^{\dagger}$,
Shan Wang$^{\dagger}$%
\thanks{\protect\hypertarget{corresponding}{}Corresponding authors}%
\hspace{0.5em},
Minghui Xu$^{\dagger}$%
\hyperlink{corresponding}{\textsuperscript{*}},
Yihao Guo$^{\ddagger}$,
Yong Yu$^{\S}$,
Xiuzhen Cheng$^{\dagger}$
}\\
$^{\dagger}$Shandong University,
Email: lihuilinlin@163.com, \{shanwang, mhxu, xzcheng\}@sdu.edu.cn\\
$^{\ddagger}$The Hong Kong Polytechnic University,
Email: yihao.guo@polyu.edu.hk\\
$^{\S}$Shaanxi Normal University,
Email: yuyong@snnu.edu.cn
}

\maketitle

\begin{abstract}
Wallet applications commonly rely on RPC services to access blockchains
without directly participating in the peer-to-peer network. This access
model introduces privacy risks: existing work exploits traffic timing to
link a monitored IP address to a blockchain pseudonym at zero transaction
cost. However, it reasons from individual transaction observations and
relies on transaction-rate filtering to eliminate persistent candidates,
limiting its effectiveness against active users.

We observe that transactions generated by the same RPC user over time form a
transaction sequence. The properties observed across these transactions
collectively reveal the target user's transaction pattern. Beyond temporal
information, encrypted RPC traffic also exposes transaction size through
submission packet lengths. This additional property helps separate
transactions with similar timing and enhances the distinction between the
target user's transaction pattern and non-target users. Our
attack maps the resulting transaction pattern to public ledger activity
without relying on transaction-rate filtering. We mathematically model the
attack success probability, conduct large-scale measurements on Ethereum
mainnet, and validate the attack using real-world MetaMask traffic.
In the numerical evaluation, assuming perfect detection and pairing, our attack achieves a success rate of \textasciitilde94\% across normal, active, and mixed target populations in 30 rounds. In the end-to-end evaluation on Sepolia, it identifies 9 of 10 targets (90\%) with a pairing accuracy of 93.20\%.
\end{abstract}

\input{Introduction}
\input{Background}
\input{related-work}
\input{Attack}
\input{design-details}
\input{Evaluation}
\input{Discussion}
\input{Conclusion}
\bibliographystyle{plainurl}
\bibliography{references}

\cleardoublepage
\appendix

\cleardoublepage

\cleardoublepage

\end{document}

%% file: Introduction.tex
\section{Introduction}
Blockchain provides users with a degree of anonymity, as blockchain
addresses serve as pseudonymous identifiers without inherent links to
real-world identities~\cite{nakamoto2008bitcoin}. Directly
participating in blockchain networks typically requires operating full
nodes, which impose substantial storage, bandwidth, and computational
costs and are therefore impractical for many users~\cite{wood2014ethereum}.
Remote Procedure Call (RPC) services provide an interface between users and blockchain networks, enabling wallet applications and
other clients to submit transactions and query blockchain states without
directly participating in the underlying peer-to-peer network~\cite{eip1474}.

Although blockchain addresses do not directly reveal users' identities,
deanonymization studies have explored how side-channel information can be
used to associate blockchain activities with their owners. Existing
approaches mainly exploit two types of information: ledger data and
network observations. At the ledger layer, address clustering techniques
analyze transaction patterns, address relationships, and behavioral
features to associate multiple pseudonyms with the same entity
~\cite{reid2011analysis,meiklejohn2013fistful,victor2020address,beres2021blockchain}.
However, such approaches do not link pseudonyms to users' network
locations or real-world identities. At the network layer, propagation-based
attacks infer transaction origins by monitoring peer-to-peer communication
patterns, including relay behavior and network-level fingerprints
~\cite{biryukov2014deanonymisation,koshy2014analysis,biryukov2015bitcoin,heimbach2025deanonymizing}.
However, these approaches target users or nodes visible within the
peer-to-peer network and cannot identify users who access blockchains
through RPC services.
Recent studies have addressed this limitation by targeting
deanonymization in the RPC-based access paradigm.
Wang et al.~\cite{wang2024deanonymizing} introduced an active deanonymization attack that injects
beacon transactions through the victim's RPC provider and exploits
transaction propagation timing to correlate the victim's IP address with
its Ethereum address. However, submitting beacon transactions incurs fees and increases the risk of detection. TRAP~\cite{wang2025time} later exploits the temporal correlation between
transaction confirmations and RPC status-query responses to link an RPC
user's IP address with its blockchain pseudonym.
It only requires the attacker to \textit{passively} observe the network traffic and ledger data, thus incurring zero transaction fees.

However, the state-of-the-art deanonymization of RPC users, i.e., TRAP, cannot work against active users~\cite{wang2025time}.
It constructs time-based candidate sets from individual transaction observations, and relies on a transaction-rate threshold to eliminate highly active candidates.
Each observation
typically constrains only a limited portion of the ledger, where multiple
unrelated transactions and pseudonyms may satisfy the same conditions.
This ambiguity is particularly pronounced for highly active addresses,
which are more likely to appear repeatedly across the resulting candidate
sets and therefore remain difficult to eliminate through multiple rounds of temporal intersection.

We find that jointly considering multiple properties of transactions across observation rounds enables the deanonymization of active blockchain users.
The properties exposed across this sequence collectively
constitute a transaction pattern associated with the target user. A
candidate pseudonym must remain compatible with this pattern across
successive transactions, rather than matching only a single observation.
Although a non-target pseudonym may coincidentally satisfy the constraints
of one transaction, maintaining such a match across the sequence becomes
increasingly unlikely. The resulting cross-transaction consistency
progressively removes non-target pseudonyms and provides a stronger basis
for mapping the observed RPC activity to the target's on-chain pseudonym.

A sequence of transactions typically exhibits a distinctive pattern in its timing and size characteristics.
Temporal information is the most immediate observable property across the transaction sequence. After a
transaction is submitted, wallets periodically query its status and receive
a confirmation result once the transaction has been included in a block,
yielding an observable temporal constraint on its on-chain inclusion.
However, timing alone may still leave multiple transactions within the same
candidate interval and therefore provide insufficient discrimination among
closely occurring on-chain transactions. Encrypted RPC traffic preserves transaction-level information beyond
timing alone. In particular, a transaction submission request contains the
serialized signed transaction itself, whose length reflects the transaction
size. This size information is also
available from the public ledger, an additional constraint that makes the transaction pattern more
distinguishable when multiple transactions exhibit similar temporal
behavior. Across the
transaction sequence, temporal and size information therefore jointly
characterize a richer transaction pattern that is observable in encrypted
RPC traffic and verifiable on the public ledger.

Based on this insight, we introduce a passive deanonymization framework
that infers transaction patterns from encrypted RPC traffic and matches them against public blockchain activity. We assume a passive
network adversary with access to a network chokepoint along the routing
path between wallet users and their RPC providers, such as a border router
or an Internet exchange point. The adversary observes encrypted traffic
metadata without injecting or modifying network traffic. Over an observation period, our framework identifies transaction-related
events in encrypted RPC traffic and derives a transaction pattern from
these observations. Temporal information bounds when the observed transactions can appear
on-chain, while transaction size helps distinguish transactions with similar temporal
behavior, making the resulting pattern more distinctive. We then match the transaction pattern against the public ledger and
progressively eliminate pseudonyms that are inconsistent with it, narrowing
the mapping to the target pseudonym associated with the monitored IP
address.

We mathematically model the attack's success probability, conduct
large-scale measurements on Ethereum mainnet ledger data, and validate the
attack using real-world traffic captured from MetaMask. Matching transaction
patterns across a transaction sequence progressively eliminates pseudonyms
that remain plausible under individual temporal observations, while
transaction size further distinguishes transactions with similar timing.
In the Ethereum mainnet ledger-based numerical evaluation, which assumes perfect event
identification and pairing, our approach achieves approximately
93--94\% success across normal, active, and mixed target populations
after 30 observation rounds. In contrast, TRAP reports 0\% success
for active users because its transaction-rate filtering excludes active
targets. These results demonstrate that transaction-pattern-based mapping
extends RPC-user deanonymization to active users without relying on
activity-based exclusion.

\noindent\textbf{Attack impact.}
The privacy risk exposed by this attack extends beyond our experimental
demonstration. Because the attack is passive, requires no cooperation from
blockchains, wallets, or RPC providers, and operates on existing user
traffic, entities with visibility into wallet--RPC communication can link
users' network locations to their blockchain pseudonyms at low operational
cost. The widespread use of RPC services creates a broad potential attack surface for linking wallet users’ IP addresses to their on-chain pseudonyms.

\noindent\textbf{Our contribution.}
First, we introduce a new perspective for RPC-user deanonymization that
reasons over transaction patterns rather than isolated transaction
observations, allowing information across a transaction sequence to jointly
constrain the target pseudonym. Second, we design a
passive deanonymization framework that identifies transaction-related events
from encrypted RPC traffic, derives transaction patterns from these
observations, and maps the resulting patterns to public ledger activity.
Transaction size provides an additional transaction-specific property that
helps distinguish transactions with similar temporal behavior.
Third, we develop an analytical model of attack success probability. We evaluate the attack across normal, active, and mixed target populations using Ethereum mainnet ledger data, and separately validate it end-to-end using real MetaMask traffic captured on Ethereum Sepolia.

%% file: Background.tex
\section{Background}
\label{sec:background}
\subsection{Blockchain Transaction Lifecycle}

A blockchain transaction is a signed instruction for transferring value or executing smart-contract logic on a blockchain network. Once created and submitted
to the network, its lifecycle progresses through several states ---
\textit{pending}, \textit{included}, and eventually \textit{final}
~\cite{Pacheco2023TransactionDone}.

At creation, a transaction issuer constructs and signs a raw transaction,
producing the corresponding transaction hash. The signed transaction is
then broadcast to the peer-to-peer network, with each receiving node
validating the transaction. Once accepted into any node's mempool, the
transaction reaches a \textit{pending} state, where it awaits selection by
a block producer---a miner under Proof-of-Work (PoW) or a validator under
Proof-of-Stake (PoS).

When a block producer selects the transaction and appends it in a newly proposed block, the transaction reaches an \textit{included} (commonly termed \textit{confirmed}) state~\cite{ethereumTransactions2025}. The timestamp of the block in which the transaction is produced, shared by every transaction in that block, is termed the \textbf{confirmation time}. The transaction is now recorded on-chain, though not yet permanent, since blocks near the chain head remain subject to reorganization.

A transaction reaches a \textit{final} state once reversal
becomes infeasible. Under PoW, confirmation is probabilistic and typically
measured by the number of blocks added after the transaction-containing
block, without a protocol-enforced finality threshold. Under PoS, this progression is additionally governed by Casper
FFG~\cite{Buterin2017Casper}: an epoch-boundary checkpoint becomes
\textit{justified} when validators representing at least two-thirds of
the total active stake attest to it, and it becomes \textit{finalized} once
the subsequent checkpoint is likewise justified.

\subsection{RPC Protocol for Blockchain}

RPC services provide clients with a lightweight communication paradigm for
accessing blockchain networks, in which an RPC service provider acts as
the intermediary between clients and the blockchain network. It runs one
or a group of full nodes for ledger synchronization and exposes
standardized RPC APIs, through which clients submit transactions, query
transaction status and on-chain data, and simulate execution.

Communication between clients and RPC providers follows the JSON-RPC
protocol~\cite{eip1474}, a stateless, lightweight
Requests and responses are structured as JSON objects.
The request JSON object typically contains four fields
--- \texttt{jsonrpc}, specifying the protocol version; \texttt{method},
identifying the method to invoke; \texttt{params}, containing its
arguments; and \texttt{id}, which uniquely identifies each request. The response contains the \texttt{jsonrpc}
and \texttt{id} fields, together with either a \texttt{result} field
carrying the returned value or an \texttt{error} field describing the
failure. The blockchain JSON-RPC protocol is transport-independent and commonly runs atop HTTPS or WebSocket Secure, both of which rely on TLS for security.

In Ethereum, for instance, a client submits a signed transaction via
\texttt{eth\_sendRawTransaction}, after which the RPC server returns
the corresponding transaction hash. From this point, the client
relies on a series of read-only methods to track the transaction's
status. Before inclusion in a block, \texttt{eth\_getTransactionByHash}
can be used to retrieve the transaction object; a null
\texttt{blockHash} and \texttt{blockNumber} indicate that the
transaction remains pending. Once included in a block,
\texttt{eth\_getTransactionReceipt} returns the execution result,
including the number of the block containing the transaction, the transaction status, gas used, and emitted logs.
Finally, the client can query the current block height via
\texttt{eth\_blockNumber} to estimate the number of confirmations by
comparing it with the transaction's inclusion block, or use
\texttt{eth\_getBlockByNumber} with the \texttt{"finalized"} block tag to
retrieve the latest finalized block according to Ethereum's consensus protocol, checking whether the transaction's inclusion block is part of the finalized chain.

%% file: related-work.tex
\section{Related Work}
\label{sec:related-work}

\textbf{Deanonymizing blockchain users.} We organize this discussion along two axes, the ledger layer and the network layer, first for Bitcoin and then for Ethereum. On the ledger layer,
Reid and Harrigan first showed that Bitcoin addresses can be grouped into
user-level entities with the multi-input heuristic, which assumes that all
input addresses of a transaction are controlled by the same entity~\cite{reid2011analysis}. Meiklejohn et al. extended this heuristic with
a change-address clustering rule and combined it with hundreds of
self-generated transactions as ground truth, mapping large address clusters
to exchanges, mining pools, gambling services, and the Silk Road
marketplace~\cite{meiklejohn2013fistful}. On the network layer, Biryukov et
al. observed that each Bitcoin client maintains a stable set of eight
outbound connections, termed entry nodes, and showed that an adversary
running supernodes can recover this set from the earliest propagation path
of a transaction and match it against known clients to obtain their IP
address~\cite{biryukov2014deanonymisation}. Concurrently,
Koshy et al. showed that anomalous
relay patterns reveal the IP address of the sender or the change-output
owner~\cite{koshy2014analysis}. Biryukov and Pustogarov later generalized
the Tor-banning attack into a full man-in-the-middle scheme and combined this with an address-cookie fingerprinting technique to persistently track Bitcoin users~\cite{biryukov2015bitcoin}.

Ethereum uses an account-based model rather than Bitcoin's UTXO model, so these ledger-layer heuristics do not transfer directly. Victor
instead proposed heuristics based on deposit-address reuse, repeated
participation in the same airdrop, and token-authorization patterns to
cluster externally owned accounts~\cite{victor2020address}. B\'eres et al.
instead used graph embeddings and behavioral quasi-identifiers to profile Ethereum addresses and reduce the anonymity set of the Tornado Cash users~\cite{beres2021blockchain}. On the
network layer, Heimbach et al. extended entry-node-style fingerprinting to
Ethereum's consensus-layer gossip network, using anomalous attestation
forwarding across subnets to locate the peer hosting a given
validator~\cite{heimbach2025deanonymizing}. The network-layer methods discussed above require
the victim to broadcast a transaction into, or otherwise be reachable
within, the P2P network.

\textbf{Deanonymizing RPC users.}
A separate line of work targets wallet users who never join the P2P network directly but instead access a blockchain through a third-party RPC provider. Wang et al. show that injecting a beacon
transaction through the same provider lets an eavesdropper match the
resulting propagation delay to the victim's transaction on Ethereum,
Bitcoin, and Solana alike~\cite{wang2024deanonymizing}. A follow-up work
eliminated the need for any injected transaction: TRAP passively correlates the timing of a wallet's status query with public block-confirmation timestamps and intersects the resulting candidate sets across a few observation rounds, deanonymizing RPC users without incurring transaction fees~\cite{wang2025time}. This approach, however, relies on a single temporal anchor; highly active addresses are difficult to eliminate through time-based intersection, while its transaction-rate filter can also exclude the true target when that target is active. Beyond deanonymization specifically, prior work has also surveyed the broader privacy exposure of wallet applications interacting with RPC and other third-party infrastructure~\cite{torres2023wallet}.

%% file: Attack.tex
\section{Attack Overview}
\label{sec:attack}
\subsection{Threat Model}
\label{sec:threat-model}

\begin{figure}[t]
    \centering
    \includegraphics[width=0.5\textwidth]{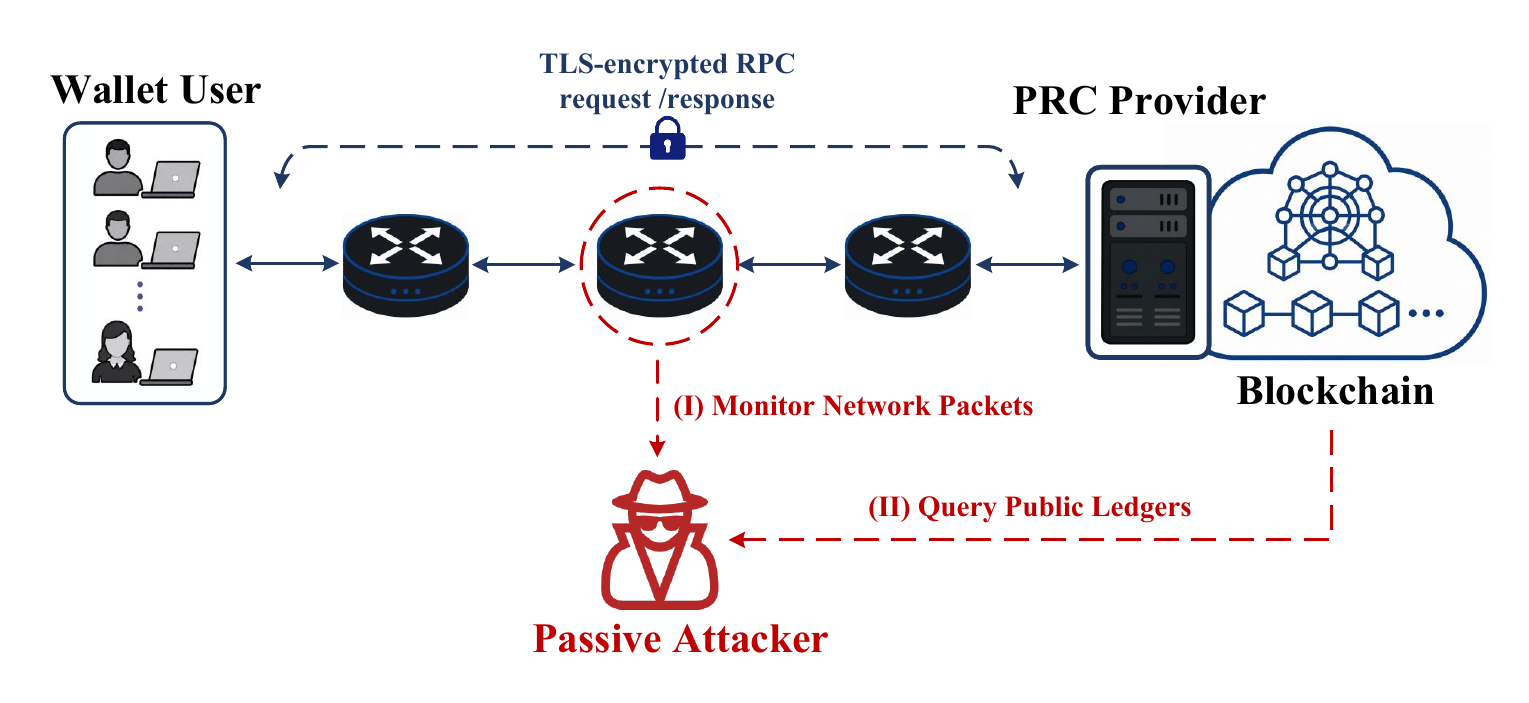}
    \caption{Threat Model}
    \label{fig:threat-model}
\end{figure}

We consider a local, passive adversary, as illustrated in Figure~\ref{fig:threat-model}.
The adversary resides at a network chokepoint along the routing path between victim wallet users and their RPC providers---e.g., a local router, an ISP, an AS, or a national border router under government surveillance. The adversary may be geographically distant from both the victim and the RPC service and need not control or even identify the full routing path; observing a single chokepoint the connection traverses, such as a border router or an Internet exchange point, suffices.

We assume that the client's IP address remains stable and unshared throughout the attack period at the observation point. NAT weakens individual-level attribution because multiple users may share the same public IP address. Tor and VPNs can prevent IP-level attribution by concealing the wallet user's actual IP address from the observer.

The adversary is strictly passive: it collects only the packets traversing that chokepoint, including unencrypted TCP/IP metadata such as the $\langle$source IP, source port, destination IP, destination port$\rangle$ quadruple, packet timestamps, and packet sizes; the RPC payload itself remains inaccessible, protected end-to-end by TLS. The four-tuple allows the adversary to distinguish concurrent TCP connections between wallet clients and RPC providers. Our attack relies entirely on this passive observation capability, with no active interference in the traffic. Unlike earlier active attacks that inject RPC traffic through the victim's own router to estimate transaction propagation delay~\cite{wang2024deanonymizing}, our adversary never submits a transaction of its own, making the attack both cheaper to mount and substantially harder to detect, as it leaves no trace distinguishable from benign traffic.

Beyond monitoring network packets (capability~I), the adversary can also freely retrieve public ledger data from the blockchain network (capability~II)---an inherent property of public ledgers, accessible to any participant without restriction. Combining these two capabilities, the adversary
matches the transaction pattern observed in the victim's traffic to
public ledger activity to identify the victim's pseudonymous address.
The attack combines multiple observation rounds for the same user, with
each round comprising one transaction send event and one transaction
receipt event. Low-fee transactions that remain pending when the
observation window closes are excluded from the analysis because no
corresponding receipt event has yet been observed. Furthermore,
achieving a high success rate typically requires tens of observation
rounds; for example, our numerical evaluation in \S6.1, which assumes perfect event identification and pairing, shows that
approximately 30 rounds are required to achieve a success rate of
about 94\%. The adversary
treats the wallet as a black box, covering both open-source and closed-source implementations.

\subsection{Insight}
\label{sec:insight}

Deanonymizing a blockchain RPC user can be viewed as a cross-domain
mapping problem: associating the transaction pattern observed in RPC
traffic with the corresponding pseudonym on the public ledger. The key is
that transactions generated by the same user expose properties that are
observable from network traffic and independently verifiable on-chain.
Over time, these properties form a transaction pattern that can
be matched across the two domains.

\begin{figure}[t]
    \centering
    \includegraphics[width=0.5\textwidth]{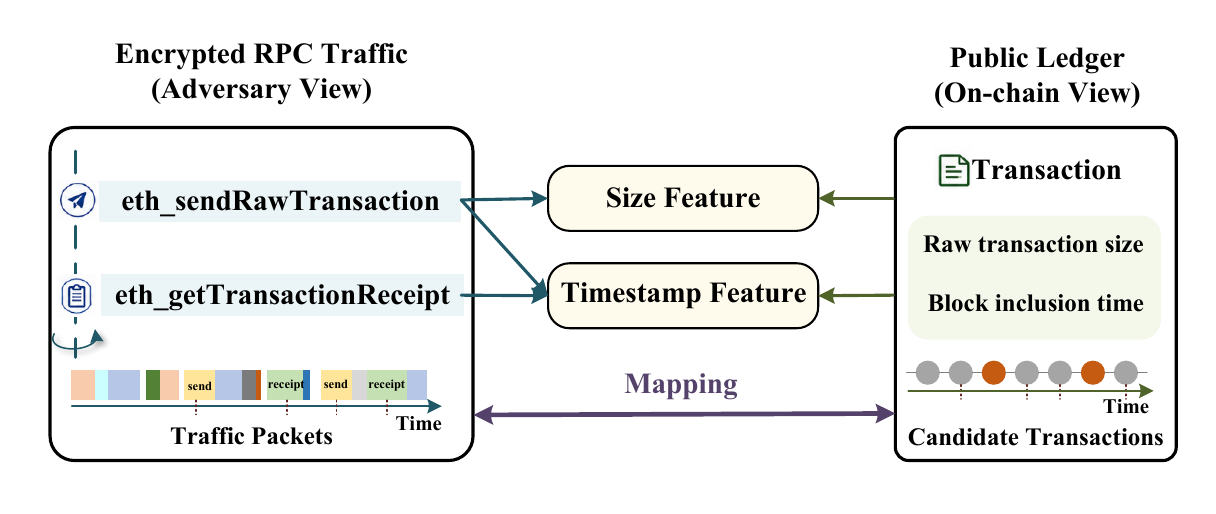}
    \caption{Cross-Domain Mapping between RPC Traffic and On-chain Activity}
    \label{fig:mapping-relation}
\end{figure}

A transaction's lifecycle turns on two moments: when a user submits it through a wallet, and the moment its inclusion in a block is confirmed. The wallet triggers the first at the moment it issues \texttt{eth\_sendRawTransaction}, whose request
carries the
hex-encoded raw signed transaction. The observable request length
can therefore be used to estimate
the transaction's raw size. We denote the observed \textsc{Send} request time by $T_\text{send}$. The wallet then queries \texttt{eth\_getTransactionReceipt} until it receives a non-null receipt after the transaction is included in a block. We denote the observed non-null \textsc{Receipt} response time by
$T_\text{receipt}$.

An eavesdropper observing this traffic can measure the size of the \textsc{Send} request and the two timestamps $T_\text{send}$ and $T_\text{receipt}$, estimating the transaction's raw size and deriving a window bracketing its inclusion time (Figure~\ref{fig:mapping-relation},
left). A candidate transaction on the ledger exposes the same two properties in the open: its own raw size and its own inclusion time (Figure~\ref{fig:mapping-relation},
right). Rather than relying on an isolated transaction match, sustained observation
yields a transaction sequence whose properties collectively define the
target user's transaction pattern. A candidate pseudonym must match this
pattern across the sequence, allowing non-target pseudonyms to be
progressively excluded. Deanonymization therefore proceeds by mapping
the observed transaction pattern, rather than any individual transaction,
to the pseudonym that best explains the corresponding on-chain activity.

\subsection{Challenges and Methodology}

\begin{figure}[t]
    \centering
    \includegraphics[width=0.5\textwidth]{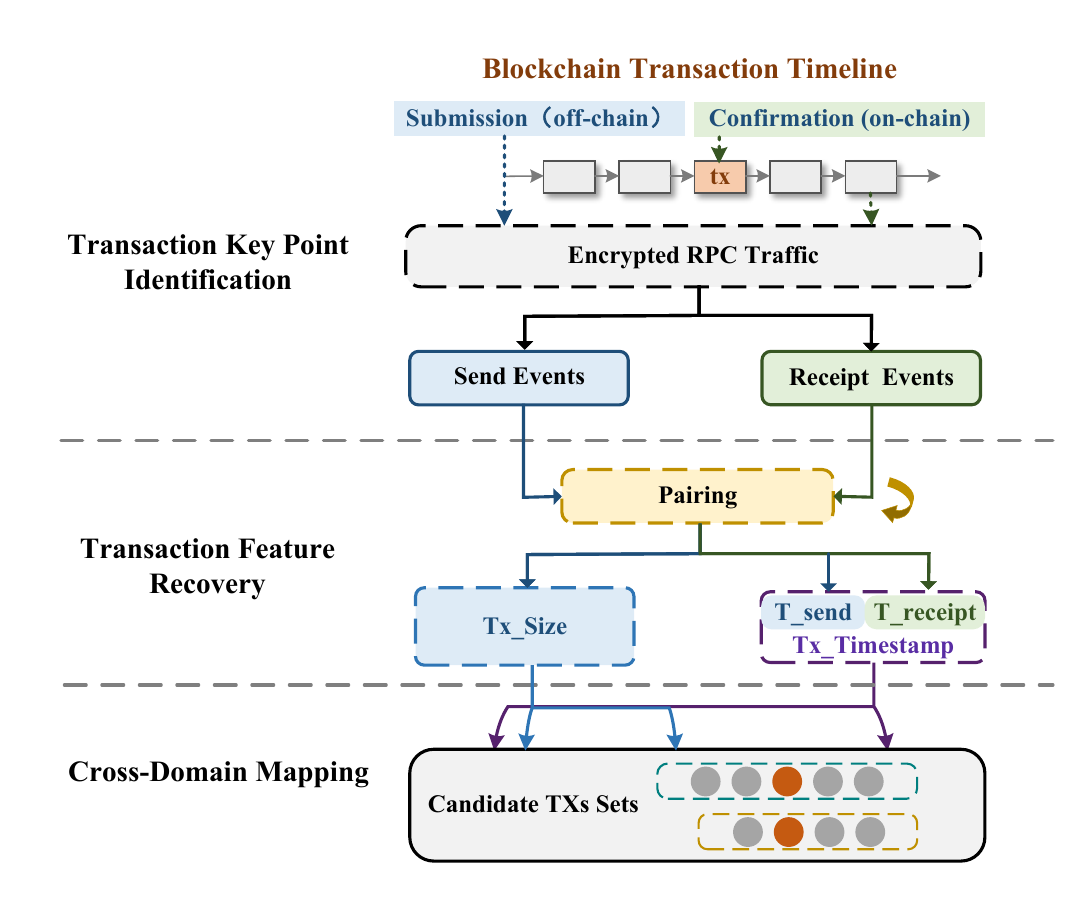}
    \caption{Overview}
    \label{fig:overview}
\end{figure}

Deanonymizing a blockchain RPC user requires three steps, as illustrated in Figure~\ref{fig:overview}. First, a transaction's lifecycle key points---submission and confirmation---realized by and queried through, respectively, the Send and Receipt calls, must be identified in the encrypted traffic between a wallet and its RPC service, where they are mixed among many unrelated RPC calls. We refer to these calls as \textsc{Send} and \textsc{Receipt} events, respectively; a \textsc{Receipt} event requires a non-null receipt response.
The identified events are then paired to a single transaction, estimating its raw size and constructing the time window bracketing its inclusion. The resulting transaction pattern is mapped against the ledger, narrowing the candidates round after round until a single candidate sender address remains. Each step faces a distinct challenge.

\medskip
\noindent\textbf{(C-I) Locating a Transaction's Lifecycle Events in
Encrypted Traffic.}
A transaction's lifecycle turns on two moments---submission and
confirmation---each surfacing in wallet--RPC traffic as a distinct
event, the \textsc{Send} event and the \textsc{Receipt} event. Both are
mixed among traffic from tens of other RPC APIs and overlap in packet
size with several of them, so no fixed size threshold reliably
isolates either. Since any later analysis presupposes knowing which
packets mark a transaction's submission and confirmation, both events
must first be located.

\smallskip
\noindent\textbf{(S-I) Joint Size--Sequence Classification}
(\S~\ref{subsec:identification}).
We cast identification as a single multi-class classification task
over a joint feature vector: packet size, direction, and inter-arrival
time, taken across a window of candidate packets, are fed to an
XGBoost classifier~\cite{chen2016xgboost,li2022packetprint} that assigns each to \textsc{Send}, \textsc{Receipt}, or \textsc{Other}. Size
reflects each API's request/response semantics; the surrounding
sequence reflects the wallet's fixed interaction logic. Combining both
in one vector lets the classifier draw on whichever signal separates a
candidate from the background traffic.

\medskip
\noindent\textbf{(C-II) Attribution of Concurrent Events to Their
Originating Transaction.}
A user issuing several transactions in close succession leaves
multiple candidate \textsc{Send} and \textsc{Receipt} events within the same window, and
their correspondence to a specific transaction is not given---nor is
it given that a correspondence exists at all, since a \textsc{Send} event's
\textsc{Receipt} can go unobserved. A transaction's raw size is recoverable
only from its own \textsc{Send} event, and its confirmation window only from
the joint timestamps of its own \textsc{Send} and \textsc{Receipt} events, so a wrong
attribution derives a wrong size and a wrong window alike, an error
invisible at any later stage.

\smallskip
\noindent\textbf{(S-II) Minimum-Cost Assignment with an Explicit
Rejection Option} (\S~\ref{subsec:pairing}).
We cast attribution as a minimum-cost assignment: each candidate
pair's cost is the negative log-likelihood of its send--receipt delay,
weighted by both events' classification confidence, with pairs outside
a bounded delay window ruled out entirely. An unmatched \textsc{Send} event
carries its own cost---the negative log-probability that no \textsc{Receipt}
was observable---so the assignment can reject a \textsc{Send} rather than force
it onto an implausible \textsc{Receipt}. The Hungarian algorithm then resolves
the globally optimal assignment across all candidates.

\medskip
\noindent\textbf{(C-III) Insufficient Resolution from a Single Round of
Observation.}
A single accepted pair yields a set of candidate sender addresses
whose ledger transactions match its estimated size and confirmation
window. This set typically contains more than one address, because
transactions from different addresses can satisfy the same constraints;
one round therefore rarely isolates the target.

\smallskip
\noindent\textbf{(S-III) Multi-Round Convergence under a Grounded Size
Tolerance} (\S~\ref{subsec:mapping}).
A candidate address survives a round only if it has at least one
transaction whose confirmation time falls within the estimated window
and whose size falls within $\gamma$ of the estimated transaction size,
where $\gamma$ is set by the estimation error rather than chosen
arbitrarily. Intersecting the address sets across rounds is monotonic, and its convergence rate depends on a
per-round matching probability $\beta(\tau_j)$ rather than a fixed
constant: since $\tau_j$ varies with what each round's transaction
actually is, a target whose transactions span heterogeneous sizes is excluded from
coincidental matches faster than one whose transactions look alike.

%% file: design-details.tex
\section{Design Details}
\label{sec:design-details}

This section describes the three stages introduced above: identifying
the \textsc{Send} and \textsc{Receipt} events from encrypted traffic
(\S~\ref{subsec:identification}), pairing the identified events to
estimate the transaction size and construct a confirmation-time window
(\S~\ref{subsec:pairing}), and mapping the resulting transaction
pattern to the public ledger to identify the target address
(\S~\ref{subsec:mapping}).

\subsection{Transaction Lifecycle Event Identification}
\label{subsec:identification}

We model the identification problem as a multi-class classification task
over encrypted RPC traffic, following TRAP~\cite{wang2025time}.
Encrypted RPC traffic still exposes distinguishable patterns
through observable packet sizes induced by RPC API semantics and packet
sequences shaped by wallet interaction logic.
The attacker first identifies RPC-related TCP packets using network-level identifiers, such as IP addresses and domain names, which are either publicly known or can be learned by observing wallet traffic.
It then exploits packet-size characteristics
induced by RPC API semantics and surrounding packet-sequence patterns
shaped by wallet RPC invocation logic to identify target RPC calls from
encrypted traffic. We extend this task from identifying a single target
RPC call to jointly classifying the two transaction-related RPC calls that mark transaction submission and confirmation.

Following the observation that wallet RPC interactions consist of
structured request-response exchanges,
we construct each {\em positive training sample} as a packet sequence containing the target packet and \(2R\) surrounding packets on the same TCP connection
, with the target packet positioned at the center.
This construction enables the model to learn the target call’s distinctive packet patterns and features.
For each packet $k$, we
extract observable packet-level features, including its size $l_k$,
transmission direction $d_k$, and inter-arrival time $t_k$. The resulting
feature sequence is flattened into a feature vector:
\[
X=[l_1,d_1,t_1,\ldots,l_{2R+1},d_{2R+1},t_{2R+1}],
\]
which is fed into an XGBoost classifier~\cite{chen2016xgboost,li2022packetprint} to assign each RPC call to one of three classes: \textsc{Send}, \textsc{Receipt}, or \textsc{Other}.
The \textsc{Send} class corresponds to
\texttt{eth\_sendRawTransaction} calls,
while the \textsc{Receipt}
class corresponds to confirmed \texttt{eth\_getTransactionReceipt} calls.

When {\em applying the trained model}, the candidate request and response
need not be adjacent in the observed packet sequence.
For \textsc{Send}, the request provides the submission timestamp
and a length feature for estimating transaction size. For
\textsc{Receipt}, the timestamp of the non-null response indicates
when the wallet observes confirmation.

\subsection{Transaction Feature Estimation}
\label{subsec:pairing}
This section pairs the \textsc{Send} and \textsc{Receipt} events
identified in encrypted traffic (\S~\ref{subsubsec:pairing}), and derives
from them the transaction's size (\S~\ref{subsubsec:size}) and
confirmation time (\S~\ref{subsubsec:time}).

\subsubsection{Pairing Events}
\label{subsubsec:pairing}

After identifying transaction-related RPC calls, the attacker obtains
individual \textsc{Send} and \textsc{Receipt} events from encrypted traffic.
However, their correspondence remains unknown, which is required for
reconstructing individual transaction lifecycles. When multiple transactions
are submitted within a short period, a \textsc{Receipt} may fall within the candidate windows of multiple \textsc{Send} events, making their
correspondence ambiguous. Moreover, some \textsc{Send} events may lack
observable corresponding \textsc{Receipt} events, resulting in unmatched
events.

The association between identified \textsc{Send} and \textsc{Receipt}
events is modeled as a temporal event association problem. Let
$\mathcal{S}=\{s_1,s_2,\ldots,s_n\}$ and
$\mathcal{R}=\{r_1,r_2,\ldots,r_m\}$ denote the identified
\textsc{Send} and \textsc{Receipt} events, respectively, where $s_i$ and
$r_j$ represent the $i$-th \textsc{Send} event and the $j$-th
\textsc{Receipt} event. The association model considers two possible outcomes for each
\textsc{Send} event: being associated with an observed \textsc{Receipt}
event or being unmatched. For each candidate pair $(s_i,r_j)$, we define
the observed Send--Receipt delay as

\begin{equation}
\label{eq:gap}
gap(i,j)=T_\text{receipt}^{j}-T_\text{send}^{i},
\end{equation}

where $T_\text{send}^{i}$ and $T_\text{receipt}^{j}$ denote the
timestamps of the corresponding events. A valid association requires the
\textsc{Receipt} event to occur after the corresponding \textsc{Send} event
within a bounded observation window $W$. Based on this temporal constraint, we formulate the association cost as a
negative-log score:

\begin{equation}
\label{eq:assoc-cost}
\small
C(i,j)=
\begin{cases}
+\infty, & gap(i,j)\notin(0,W],\\[4pt]
\begin{aligned}[t]
&-\log P_D-\log f_D(gap(i,j))\\
&\quad-\log p_{\mathrm{send}}(i)-\log p_{\mathrm{recv}}(j),
\end{aligned}
& \mathrm{otherwise}.
\end{cases}
\end{equation}

where $f_D(\cdot)$ represents the probability density function of the
Send--Receipt delay for valid associations, $P_D$ represents the probability
that a true \textsc{Send} event has an observable corresponding
\textsc{Receipt} event, and $p_{\mathrm{send}}(i)$ and
$p_{\mathrm{recv}}(j)$ denote the classification confidence scores of the
corresponding events obtained from the event identification stage.

For an unmatched \textsc{Send} event, the rejection cost is determined by
the probability of not observing a corresponding \textsc{Receipt} event:

\begin{equation}
\label{eq:reject-cost}
C(i,\emptyset)=-\log(1-P_D),
\end{equation}

where $\emptyset$ indicates that the $i$-th \textsc{Send} event remains
unmatched.

The final pairing is obtained by minimizing the total association cost over
all possible assignments:

\begin{equation}
\label{eq:assignment}
\pi^*=
\arg\min_{\pi}
\sum_i C(i,\pi(i)),
\end{equation}

where $\pi$ denotes an assignment mapping each \textsc{Send} event to
either a \textsc{Receipt} event or the rejection option $\emptyset$. Each \textsc{Receipt} event can be assigned to at most one \textsc{Send} event. Unmatched events incur the same penalty on both sides.
The optimal assignment is obtained by solving the minimum-cost assignment
problem using the Hungarian algorithm~\cite{kuhn1955hungarian,wojke2017simple}.

\subsubsection{Estimating Transaction Size from the Send Event}
\label{subsubsec:size}

Besides temporal information, the transaction submission request exposes
a second observable feature: the serialized transaction size. A request to \texttt{eth\_sendRawTransaction} carries the JSON object
\begin{quote}
\small
\begin{verbatim}
{"jsonrpc":"2.0",
 "method":"eth_sendRawTransaction",
 "id":N,
 "params":["0xHEX"]}
\end{verbatim}
\end{quote}
where HEX is the RLP-encoded, signed transaction itself, rendered as a hex string. Every byte of the transaction surfaces as exactly two ASCII characters in the request body, the length of the JSON object

\begin{equation}
\label{eq:ljson}
L_\text{JSON} = 2L_\text{tx} + O_\text{RPC}
\end{equation}

where $L_\text{tx}$ is the transaction's raw byte length, and $O_\text{RPC}$ is the overhead beyond the transaction's hex digits, comprising the \texttt{jsonrpc}, \texttt{method}, and \texttt{params} scaffolding along with the request identifier \texttt{id}. The JSON-RPC \texttt{id} field can be an integer or a string. MetaMask uses either 15- or 16-digit integers or 21-character ASCII strings (23~bytes including quotation marks). Accordingly, $O_{\mathrm{RPC}}$ ranges from 88 to 96~bytes.

The JSON-RPC message is transported over HTTP/2 and TLS before being
observed as encrypted traffic. Let $L_{\mathrm{tcp}}$ denote the observed
TCP payload length carrying the TLS-protected HTTP/2 data. It can be
modeled as

\begin{equation}
\label{eq:ltcp}
L_{\mathrm{tcp}}
=
L_{\mathrm{JSON}}
+
O_{\mathrm{HTTP}/2}
+
O_{\mathrm{TLS}} .
\end{equation}

Here, $O_{\mathrm{HTTP}/2}$ represents the overhead introduced by
encapsulating the JSON-RPC body into an HTTP/2 DATA frame, and
$O_{\mathrm{TLS}}$ denotes the TLS record overhead introduced during
encryption. For a single unpadded HTTP/2 DATA frame,
$O_{\mathrm{HTTP}/2}=9$~B. The TLS overhead depends on the protocol
version and cipher suite, as summarized in Table~\ref{tab:overhead}. Both are visible to the eavesdropper independent of decryption: the TLS handshake negotiates the protocol version and cipher suite in cleartext, in the ClientHello and ServerHello messages, before any application data is encrypted.

\begin{table}[h]
\centering
\caption{Protocol Overhead under Representative Stacks}
\label{tab:overhead}
\vspace{2pt}
\small
\setlength{\tabcolsep}{4pt}
\begin{tabular}{@{}lccccc@{}}
\toprule
\textbf{Protocol Stack} & \textbf{Header} & \textbf{Nonce} &
\textbf{Type} & \textbf{Auth Tag} & $\mathbf{O}_{\mathrm{TLS}}$ \\
\midrule
HTTP/2 + TLS 1.2 & 5B & 8B & 0B & 16B & 29B \\
HTTP/2 + TLS 1.3 & 5B & 0B & 1B & 16B & 22B \\
\bottomrule
\end{tabular}

\vspace{4pt}
\begin{minipage}{\linewidth}
\footnotesize
Both stacks use an AEAD cipher (AES-GCM for TLS~1.2; AES-GCM or
ChaCha20-Poly1305 for TLS~1.3). TLS~1.2 sends the nonce in cleartext;
TLS~1.3 derives it implicitly, adding none. \textit{Type} is the content
type: free in TLS~1.2's 5~B header, but a 1~B addition inside TLS~1.3's
encrypted payload.
\end{minipage}
\end{table}
The transaction's raw byte size is therefore estimated as

\begin{equation}
\label{eq:ltx}
L_\text{tx} = \frac{L_\text{tcp} - O_\text{RPC} - O_{\text{HTTP}/2} - O_\text{TLS}}{2}
\end{equation}

Since $O_{\mathrm{RPC}}$ is unknown at inference time, we use the
midpoint of its range, 92~B. Under the assumed RPC overhead range, the
transaction-size interval is centered on the point estimate with a tolerance
of $\pm 2\,\mathrm{B}$.

\subsubsection{Bounding $T_\text{confirm}$ via Paired Events}
\label{subsubsec:time}
\begin{figure}[t]
\centering
 \includegraphics[width=0.5\textwidth]{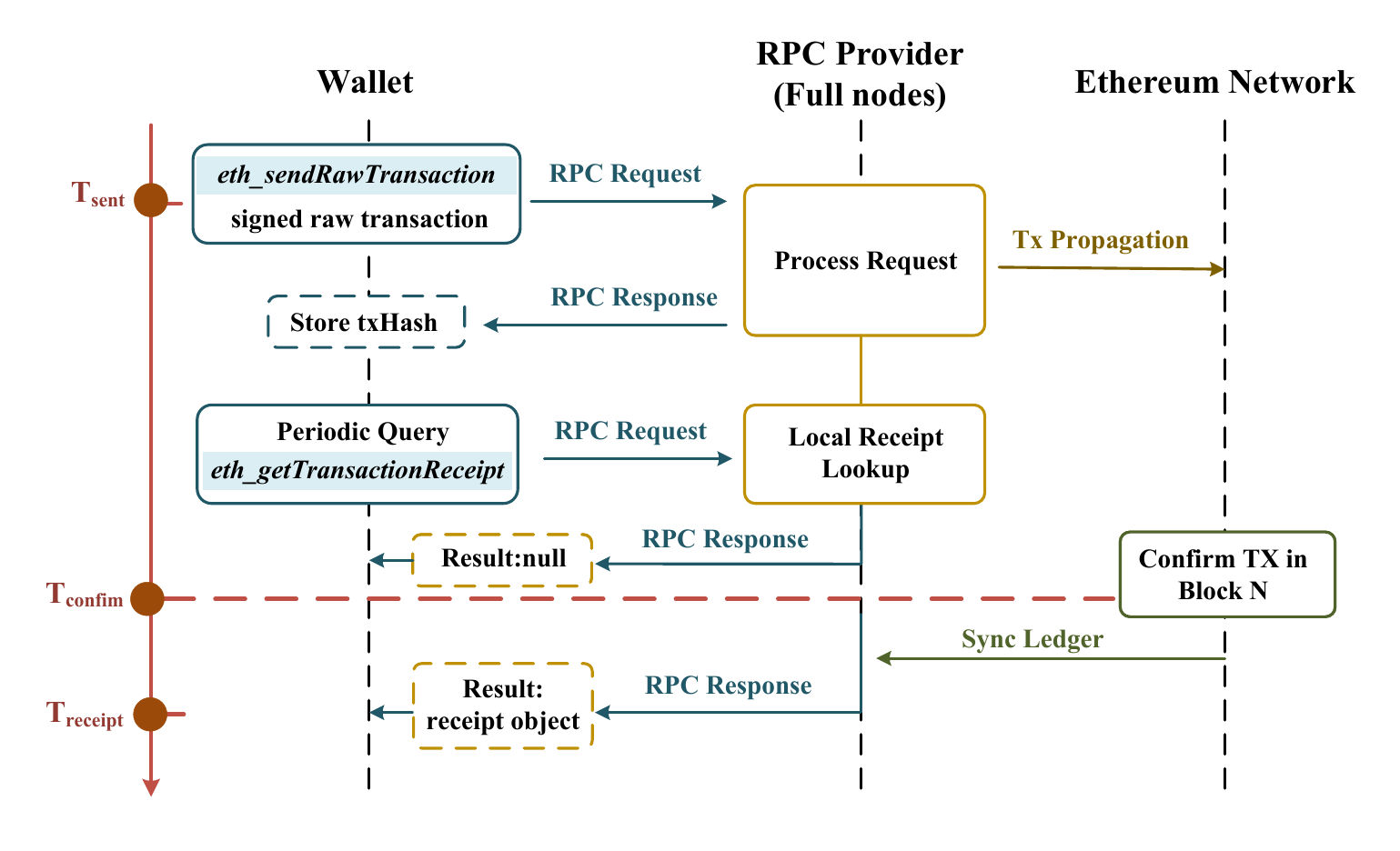}
\caption{Wallet--RPC--Blockchain Interaction Workflow}
\label{fig:rpc-apis}
\end{figure}

The sequence of RPC calls among a wallet, an RPC provider, and the Ethereum network for a single transaction is illustrated in Figure~\ref{fig:rpc-apis}.

It starts with one manual action: the user hits send, after which the wallet issues \texttt{eth\_sendRawTransaction}, handing the RPC provider the signed raw transaction. This is
the transaction's submission. The attacker observes the resulting request when it passes the monitoring point at
$T_\text{send}$. All subsequent actions are then performed automatically by the wallet, the RPC provider, and the blockchain network. The RPC provider processes this request, propagates the transaction to the Ethereum network, and returns a transaction hash to the wallet, which stores it for later use. From this point on, the wallet periodically queries the RPC provider with \texttt{eth\_getTransactionReceipt} to check the transaction's status. Independently, at some point during this polling, the transaction is confirmed in block $N$ on the Ethereum network, an event we denote $T_\text{confirm}$, the on-chain confirmation. This event is invisible to the wallet: at this moment, the RPC provider's local view of the ledger may not yet reflect the confirmation, so the query still returns a null result. Only after the RPC provider's local nodes synchronize with the latest ledger state does a subsequent query return a non-null receipt object. The attacker observes the resulting response at $T_\text{receipt}$;
the wallet stops polling after receiving it.

The attacker, however, observes neither $T_\text{confirm}$ nor the traffic to the RPC provider's own ledger sync; only $T_\text{send}$ and $T_\text{receipt}$ are observed at the monitoring point. This is nonetheless sufficient to bound $T_\text{confirm}$. The lower bound holds because the \textsc{Send} request is observed before the
RPC provider processes it, and thus before the transaction can be
confirmed, so $T_\text{confirm} \geq T_\text{send}$. The upper bound follows from what a non-null receipt implies: the wallet only receives a valid receipt object once the transaction has been confirmed and synchronized into the RPC provider's local ledger, so the very fact of observing a non-null response at $T_\text{receipt}$ guarantees $T_\text{confirm} \leq T_\text{receipt}$. Combining the two gives

\begin{equation}
\label{eq:time-bound}
T_\text{send} \leq T_\text{confirm} \leq T_\text{receipt},
\end{equation}

a bound that holds by construction, not by assumption; it requires no knowledge of block time, polling interval, or any other blockchain-specific parameter.

\subsection{Cross-Domain Mapping}
\label{subsec:mapping}
This section maps the recovered transaction pattern to public ledger
transactions to narrow the candidate set (\S~\ref{subsubsec:mapping}), and then analyzes the probability of
successful deanonymization (\S~\ref{subsubsec:modelling}).

\subsubsection{Mapping the Transaction Pattern}
\label{subsubsec:mapping}

Let the transaction pattern be $(o_1,\dots,o_m)$, where $m$ is the number of observation rounds.
Each round corresponds to a \textsc{Send} request and its associated non-null
\textsc{Receipt} response, indicating that the transaction has been
successfully submitted to the network and confirmed on the ledger. Then
$o_j=(L_{\mathrm{tx}}^{(j)},T_\text{send}^{(j)},
T_\text{receipt}^{(j)})$ denotes the transaction observation
recovered from the $j$-th round. Each observation induces
a set of candidate sender addresses.

\begin{equation}
\label{eq:candidate-set}
\begin{aligned}
S_j=\{\,\operatorname{sender}(\tau)\mid&\ \tau\in\mathcal{L}\ \\
&\land
\ \mathrm{conf}(\tau)\in
[T_\text{send}^{(j)},
T_\text{receipt}^{(j)}] \\
&\land\
|\mathrm{size}(\tau)-L_{\mathrm{tx}}^{(j)}|\leq\gamma
\,\},
\end{aligned}
\end{equation}

where $\mathcal{L}$ denotes the set of all ledger transactions,
$\mathrm{conf}(\tau)$ represents the confirmation timestamp of transaction
$\tau$, $\mathrm{size}(\tau)$ represents the size of
transaction $\tau$, and $\operatorname{sender}(\tau)$ is the sender address
of transaction $\tau$. The candidate set $S_j$ contains addresses that
sent at least one transaction satisfying both the time and size
constraints. Here, $\gamma$ denotes the
size-matching tolerance, which is set to
2~B according to the maximum uncertainty introduced by the hidden
JSON-RPC identifier length.

Under correct event identification and pairing, the target transaction's
sender address is included in $S_j$ in each observation round.
The final candidate set is obtained by intersecting all per-round address sets.

\begin{equation}
\label{eq:intersection}
S=\bigcap_{j=1}^{m}S_j .
\end{equation}

The candidate set can only shrink or stay the same as more observations are included,
since $S\subseteq S_j$ for every $j$. The mapping process continues as
additional transaction observations are collected. A successful
deanonymization requires the intersection to contain only the target
address; otherwise, the monitored IP address remains associated with
multiple possible sender addresses. Therefore,
the stop criterion is defined as $|S|=1$. The identification succeeds
when the only address in the resulting intersection is exactly the
target address.

\subsubsection{Modeling the Attack}
\label{subsubsec:modelling}

Based on the mapping procedure, a successful deanonymization attack requires that
the target pseudonym remains associated with the observed transaction
pattern across all observation rounds while all non-target pseudonyms are
excluded. We therefore decompose the attack success probability into the
target pseudonym inclusion probability $P_t$ and the non-target pseudonym
exclusion probability $P_t'$.

\begin{equation}
\label{eq:success-decompose}
P(E)=P_t\cdot P_t',
\end{equation}

The following analysis provides an analytical approximation under
independent-round and independent-address assumptions.

\noindent\textbf{Target pseudonym inclusion probability, $P_t$.}
The target pseudonym remains included only when the corresponding
transaction observation is correctly identified and associated in each
round. Let $\alpha$ denote the probability of successful event
identification and pairing in a single round. Assuming identical and
independent round-level success probability, the probability that the target
pseudonym survives all $m$ rounds is

\begin{equation}
\label{eq:pt}
P_t=\alpha^m .
\end{equation}

\noindent\textbf{Non-target pseudonym exclusion probability, $P_t'$.}
For each non-target pseudonym $s_i \in S_1 \setminus \{s_t\}$, we model its transaction arrivals as a
Poisson process with rate $\lambda_i$. In observation round $j$, a
transaction generated by $s_i$ remains in the candidate set only if it
satisfies both the temporal constraint and the transaction-size constraint.
Let $\beta(\tau_j)$ denote the probability that a randomly selected ledger
transaction matches the target transaction size $\tau_j$ within the
matching tolerance.

Under the independent thinning approximation, transactions generated by
$s_i$ that satisfy both constraints form a Poisson process with rate
$\lambda_i\beta(\tau_j)$. Therefore, the probability that at least one
transaction from $s_i$ remains in the candidate set during round $j$ is

\begin{equation}
\label{eq:qi}
q_i(j)=1-e^{-\lambda_iT\beta(\tau_j)},
\end{equation}

where $T$ denotes the duration of the observed time window.

The first round establishes the initial candidate set
$S_1$. Given $S_1$, Equations~(14)--(16) characterize the elimination
of non-target addresses from $S_1$ over the subsequent rounds.
Therefore, these equations begin at $j=2$. A non-target pseudonym is
excluded if it has no matching
transaction in at least one subsequent round. Its exclusion probability
after $m$ rounds is

\begin{equation}
\label{eq:fi}
f_i
=
1-\prod_{j=2}^{m}
\left(
1-e^{-\lambda_iT\beta(\tau_j)}
\right).
\end{equation}

Let $n=|S_1|$, with $s_t \in S_1$. Assuming transaction processes of different pseudonyms are independent, the
probability that all $n-1$ non-target pseudonyms in $S_1$ are excluded is

\begin{equation}
\label{eq:ptprime}
P_t'
=
\prod_{\substack{i=1\\i\neq t}}^{n} f_i
=
\prod_{\substack{i=1\\i\neq t}}^{n}
\left[
1-\prod_{j=2}^{m}
\left(
1-e^{-\lambda_iT\beta(\tau_j)}
\right)
\right].
\end{equation}

Combining the two components yields the overall attack success probability:

\begin{equation}
\label{eq:success-prob}
P
=
\alpha^m
\prod_{\substack{i=1\\i\neq t}}^{n}
\left[
1-\prod_{j=2}^{m}
\left(
1-e^{-\lambda_iT\beta(\tau_j)}
\right)
\right].
\end{equation}

The transaction-size constraint reduces false candidates through the factor
$\beta(\tau_j)$. Smaller values of $\beta(\tau_j)$ indicate that fewer
unrelated transactions satisfy the size constraint, allowing non-target
pseudonyms to be eliminated more rapidly. Consequently, the attack success
probability depends not only on the number of observations but also on the
transaction-size regions occupied by the target transactions.

%% file: Evaluation.tex
\section{Evaluation}
\subsection{Measurement-Based Numerical Evaluation}
\label{subsec:measurement-based-evaluation}

To evaluate attack success rates under real-world ledger activity, we collect one
week of Ethereum mainnet data, from August 8, 00:00 to August 15, 00:00
UTC, 2026, comprising 50,189 blocks, 17,255,307 transactions, and 3,188,957
distinct user addresses. To isolate the discriminative power of transaction patterns,
we assume perfect event identification and
event pairing in every round ($\alpha=1$, hence $P_t=1$ in Eq.~\ref{eq:pt}).
For each address, we estimate its transaction arrival rate $\lambda_i$ and
classify it as \textit{Active} or \textit{Normal} by comparing $\lambda_i$
against a fixed rate threshold $\theta_\lambda$($\approx$24.12 transactions/day, following TRAP~\cite{wang2025time}). Active users account for 0.21\%
(6,789 of 3,188,957) of the observed addresses. We then construct three
target populations: \textit{Active}, containing only active users;
\textit{Normal}, containing only normal users; and \textit{Mixed},
containing both. From the one-week Ethereum mainnet ledger, we
independently sample 2,000 addresses without replacement from each of the
\textit{Active}, \textit{Normal}, and \textit{Mixed} populations. For each $m$, we include only addresses that sent at least $m$ transactions
during the observation period and sample $m$ of their transactions per
address without replacement, one per round.

\begin{figure}[t]
    \centering
     \includegraphics[width=\columnwidth]{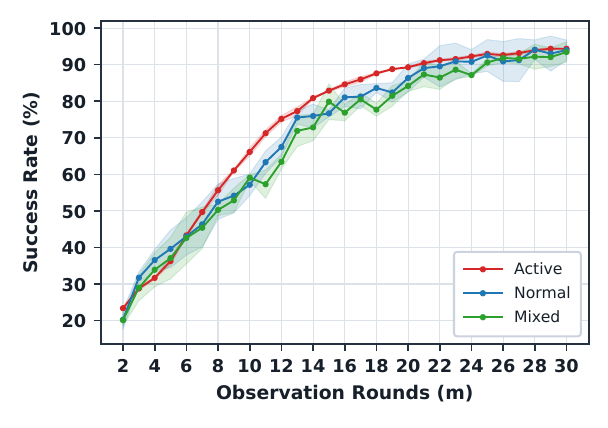}
    \caption{The Success Rate with Varying Observation Rounds}
    \label{fig:success-rate}
\end{figure}

We first examine the effect of the number of observation rounds on attack success by
evaluating how the transaction pattern evolves as more transactions are
observed. Figure~\ref{fig:success-rate} reports attack success as a function of the
number of observation rounds $m$ ($m=2$--$30$), with means and standard
deviations computed over three random seeds. Across all three populations,
the success rate generally increases with $m$, from approximately 20--23\%
at $m=2$ to 93--94\% at $m=30$.
As $m$ increases,
however, the gaps among the three populations diminish and all three curves
approach similar success rates. This result indicates that, under our
measurement setting, target activity has limited impact on the eventual
success rate. As more transactions are observed, the accumulated transaction
pattern imposes increasingly restrictive constraints on candidate
pseudonyms, progressively eliminating those that fail to match the
sequence.

\begin{figure}[t]
    \centering
     \includegraphics[width=\columnwidth]{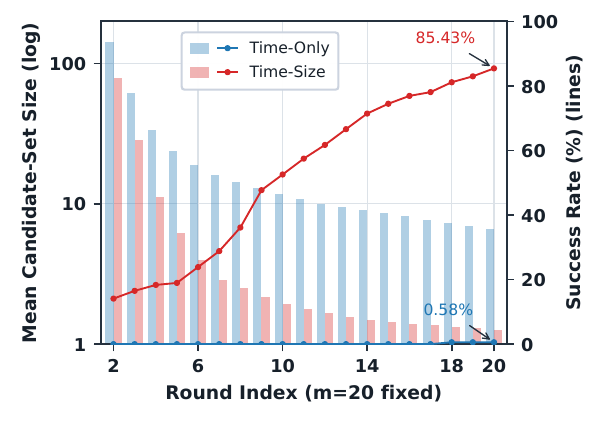}

    \caption{Round-by-Round Candidate-Set Size and Success Rate at m=20}
    \label{fig:round-by-round}

\end{figure}

To isolate the contribution of transaction size, we compare the full method
with a time-only variant.
Figure~\ref{fig:round-by-round} compares
Time-Only and Time-Size within the same 20-round observation on the
\textit{Mixed} population, with active-user exclusion disabled in both
settings. Under Time-Only, the mean candidate-set size decreases from 142.3
at round 2 to 6.6 at round 20, while the success rate remains below 1\%
(0.6\% at round 20). High-frequency addresses are more likely to reappear
within temporal windows across rounds and are therefore harder to eliminate
using temporal constraints alone. In contrast, adding transaction size
reduces the mean candidate-set size from 79.1 to 1.27 and raises the success
rate to 85.4\% at round 20. These results show that size adds
transaction-specific information to the observed pattern, substantially
reducing ambiguity left by temporal constraints alone without relying on
active-user exclusion.

\begin{figure}[t]
    \centering
     \includegraphics[width=\columnwidth]{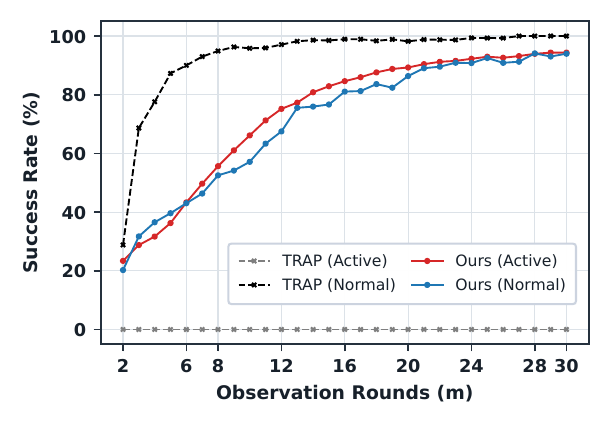}
    \caption{TRAP vs. Ours Success Rate across Active and Normal Populations}
    \label{fig:TRAPVSOurs}
\end{figure}

We evaluate our attack and TRAP~\cite{wang2025time} using
the same ledger dataset, sampled targets and transactions, assumption
of perfect event identification, and three-block attack window. TRAP
first excludes active users and then relies solely on transaction-timing
features for deanonymization. Under this procedure, TRAP does not
identify active targets, whereas our method does.
Figure~\ref{fig:TRAPVSOurs} reports success rates for \textit{Normal} and
\textit{Active} targets over $m=2$--$30$, averaged over three random seeds.
For \textit{Normal} targets, TRAP converges faster, reaching 68.6\% at
$m=3$ and approaching 100\% as $m$ increases, whereas our approach reaches
approximately 94\% at $m=30$. TRAP benefits from explicitly removing
high-frequency candidates once the target is assumed to be normal. For
\textit{Active} targets, however, TRAP achieves 0\% success across all
values of $m$, because its optimized identification procedure does not
uniquely identify targets above the transaction-rate threshold. Our
approach requires no activity-based exclusion and remains effective for
active targets, reaching 94.4\% at $m=30$. Thus, TRAP provides faster
convergence when its normal-user assumption holds, whereas our approach
retains high success for active targets by matching transaction patterns
without filtering candidates by transaction rate.

TRAP's activity-based filtering can produce false identification when the
target itself is active. In one representative case, two rounds of temporal
intersection leave 66 candidate pseudonyms, including the true target.
Among them, 65, including the target, exceed the activity threshold, leaving
one unrelated normal pseudonym as the sole survivor after filtering. In our evaluation of the \textit{Mixed} population, TRAP returns a unique but incorrect result for an active victim with a probability of only 0.033\%. Our
approach avoids this failure mode by not filtering candidates according to
transaction rate. Instead, candidates at all activity levels are retained
and progressively excluded only when their on-chain transactions fail to
match the observed transaction pattern.

\subsection{Real-World Attack Results}
\subsubsection{Experimental Setup}
\label{subsec:experimental-setup}

We evaluate our attack pipeline using MetaMask v13.43.0, a widely used
Ethereum wallet extension. To collect traffic for labeling at scale, we use
Selenium to control the browser and pywinauto to interact with
MetaMask popup windows. The automation follows the wallet interaction
sequence for submitting transactions and invoking contract calls.
Traffic capture and offline analysis are performed on a machine with
a 12th Gen Intel Core i7-1260P (2.10 GHz) and 16 GB of RAM.

We collect real encrypted wallet-to-RPC traffic on Ethereum
mainnet and the Sepolia testnet. All traffic between the automated wallet client and its RPC
provider is captured with Wireshark. For each session, we also log TLS
session keys via \texttt{SSLKEYLOGFILE}, allowing the captures to be
decrypted offline and the underlying RPC methods to be recovered for
ground-truth labeling. This decryption is used only to generate evaluation
labels; the attack pipeline operates solely on encrypted traffic metadata
and has no access to TLS session keys. The dataset used
for each experiment is described in its corresponding evaluation
section.

\subsubsection{Identification Performance}
\label{subsec:identification_performance}

We evaluate the performance of the classifier in identifying
transaction-related RPC calls using traffic collected from the Ethereum
Sepolia testnet. We chronologically collect ten independent
traffic captures, each corresponding to a distinct target. All ten captures were collected on the same local network. The ten
captures contain 153,919 RPC calls
for which both the request and response were observed, including
2,726 \texttt{eth\_sendRawTransaction} calls,
2,714 \texttt{eth\_getTransactionReceipt} calls with non-null
responses, and 148,479 other RPC calls. We adopt a
leave-one-capture-out strategy to ensure that the training and test
traffic datasets are strictly separated and non-overlapping.
Specifically, nine captures are used for training, while the remaining
one capture is reserved for testing. Decrypted traffic provides training labels and
evaluation ground truth. When classifying held-out captures, the
classifiers use only observable traffic metadata.

We evaluate the effect of RPC packet interleaving caused by HTTP/2 multiplexing, which may alter packet-sequence features when multiple RPC calls occur concurrently. Interleaved traffic accounts for only 10.72\% of transaction-receipt traffic, indicating that interleaving occurs infrequently. This is reasonable because wallets typically invoke RPC APIs according to predefined business logic and rarely issue multiple RPC calls concurrently. We further compare identification recall on the complete traffic dataset, which includes both normal and interleaved traffic, with that on a dataset from which interleaved traffic has been excluded. At \(R=4\), the \textsc{Send} identification recalls are 99.93\% and 99.95\%, respectively, while the corresponding \textsc{Receipt} identification recalls are 99.52\% and 99.50\%. These results indicate that HTTP/2 multiplexing has only a negligible effect on transaction-event identification recall.

\begin{figure}[t]
    \centering
     \includegraphics[width=\columnwidth]{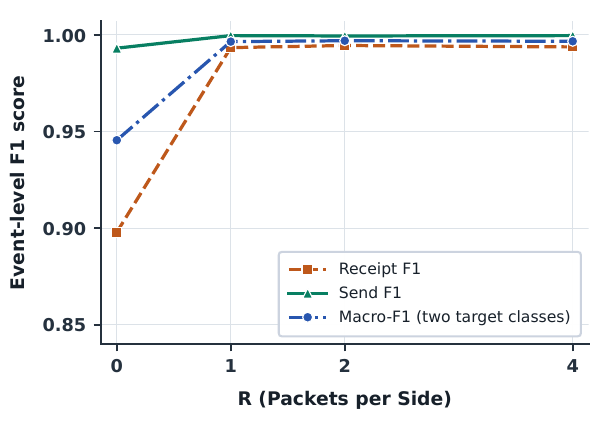}
    \caption{Identification Performance of Transaction-Related RPC Calls}
    \label{fig:identification-performance}
\end{figure}

Figure~\ref{fig:identification-performance} shows the event-level F1
scores for \textsc{Send} and \textsc{Receipt} at different context
radii $R$. A detection is correct when both the predicted event type
and the identified TLS record match the ground truth. Macro-F1 is the
unweighted mean of the F1 scores for \textsc{Send} and \textsc{Receipt}.
Increasing $R$ from 0 to 1 raises Macro-F1 from 94.55\% to 99.65\%.
At $R=0$, \textsc{Receipt} achieves an F1 score of 89.79\%, which
rises to 99.34\% when neighboring packet features are included at $R=1$.
This improvement shows that neighboring packets provide useful context for identifying \textsc{Receipt} events. \textsc{Send} achieves 99.31\% F1
using only the center packet and reaches 99.96\% at $R=1$. Further
increases in context size yield only marginal changes, with Macro-F1
ranging from 99.65\% to 99.70\% across $R=1,2,4$. The high
identification accuracy is primarily attributable to the distinctive
packet-size and sequence features of RPC traffic. Our attack focuses
exclusively on RPC traffic rather than distinguishing it from other
types of network traffic, which further contributes to the high
identification accuracy.

\subsubsection{Pairing Performance}
\label{subsec:pairing_performance}

The pairing performance is evaluated using the Ethereum Sepolia traffic
dataset described in \S~\ref{subsec:identification_performance}.
The pairing stage reconstructs transaction lifecycles from identified
\textsc{Send} and \textsc{Receipt} events. The evaluation covers ten
independent traffic captures, with each capture used as the target in turn
and the remaining captures used to estimate the delay distribution and
association parameters. Ground-truth Send--Receipt correspondence is
obtained from transaction records collected during data generation.

\begin{figure}[t]
    \centering
    \includegraphics[width=\columnwidth]{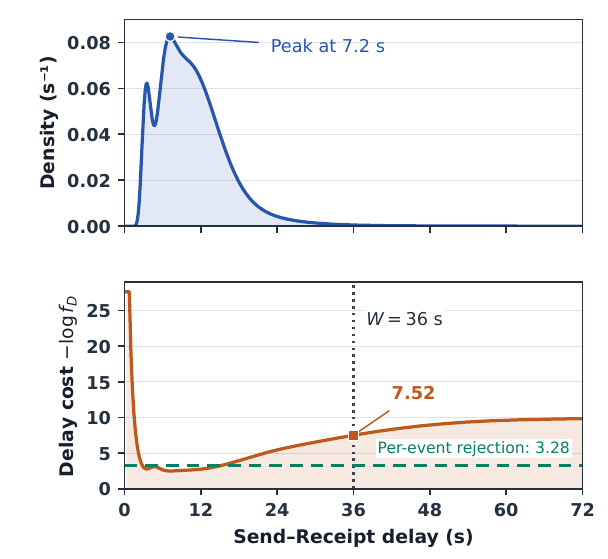}
    \caption{Send--Receipt Delay Distribution and the Corresponding Association Cost}
    \label{fig:send-receipt-delay}
\end{figure}

We estimate the Send--Receipt delay density using kernel density
estimation (KDE) on ground-truth Send--Receipt pairs.
In Figure~\ref{fig:send-receipt-delay}, the density peaks at approximately
7.2\,s and declines at longer delays. Among candidates within the same window, the delay term
$-\log f_D(\mathrm{gap})$ favors delays that are more common
in the ground-truth pairs. At the 36\,s window boundary, the delay term is 7.52.
The horizontal dashed line shows the per-event rejection cost of 3.28.

\begin{figure}[t]
    \centering
    \includegraphics[width=\columnwidth]{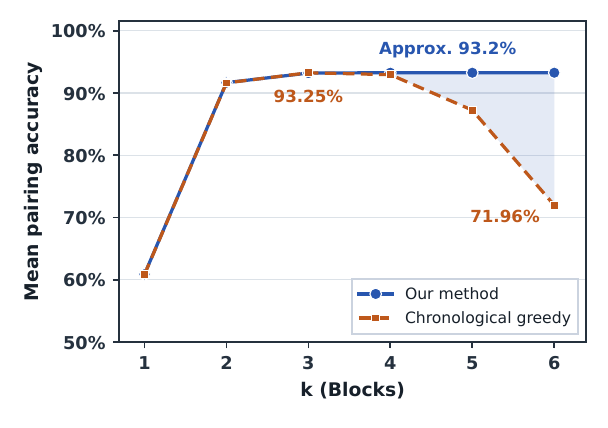}
    \caption{Pairing Accuracy under Different Observation Windows}
    \label{fig:pairing-accuracy}
\end{figure}

The proposed cost-based assignment solved by the Hungarian algorithm is
compared with a chronological greedy baseline, which matches each
\textsc{Send} event to the nearest available \textsc{Receipt} event in
time without a rejection option. Figure~\ref{fig:pairing-accuracy} reports the mean pairing accuracy
for windows of $k \in \{1,2,3,4,5,6\}$ nominal block intervals,
using a 12\,s interval for Sepolia. For each window, we average across captures the fraction of
identified \textsc{Send} events matched to their true \textsc{Receipt}. Larger windows expand the candidate association space
and increase ambiguity. The proposed method remains stable at
approximately 93.20\%, whereas the greedy
baseline degrades as the window expands, decreasing from 93.25\% at
$k=3$ to 71.96\% at $k=6$. The performance gap increases as the candidate
association space becomes larger, highlighting the importance of
ambiguity-aware association.

\subsubsection{Effectiveness of the Size Estimation}
\label{eval:subsubsec:size}

The size estimation is evaluated by measuring whether the inferred
transaction-size interval contains the true transaction size. For each
identified \textsc{Send} event, the transaction size is estimated from the
observed encrypted traffic length with the protocol overhead characterized
above.

The evaluation uses 2,749 \textsc{Send} events from Ethereum Sepolia and 731
from Ethereum mainnet. The Sepolia captures use HTTP/2 over TLS~1.2, while the
mainnet captures use HTTP/2 over TLS~1.2 or TLS~1.3. The ground-truth sizes
are obtained by reconstructing serialized transactions from
\texttt{eth\_getTransactionByHash} responses.

When the TCP segment carrying a \textsc{Send} request contains two TLS
records, we apply the estimator to the wire length of the longer record.
Decrypted traces confirm that the selected record carries the HTTP/2 DATA
frame in all such cases in our evaluation.
As shown in Table~\ref{tab:tx_size_interval}, the estimated intervals
contain the true transaction sizes for all evaluated \textsc{Send} events,
achieving 100\% coverage on both networks.

\begin{table}[t]
\centering
\caption{Coverage of True Transaction Sizes by the Estimated Interval}
\label{tab:tx_size_interval}

\vspace{2pt} %

\setlength{\tabcolsep}{3.5pt} %
\begin{tabular}{@{}lccc@{}}
\toprule
\textbf{Blockchain} & \textbf{Protocol Stack} & \textbf{Instances} &
\textbf{Coverage} \\
\midrule
Ethereum & HTTP/2 + TLS 1.2/1.3 & 731    & 100\%   \\
Sepolia  & HTTP/2 + TLS 1.2 & 2,749 & 100\% \\
\bottomrule
\end{tabular}
\vspace{4pt}
\end{table}

\subsubsection{Effectiveness of the Observable Time Window}
\label{eval:subsubsec:time}

Table~\ref{tab:target_transactions} reports the coverage of transaction
confirmation timestamps $T_\text{confirm}$ achieved by different time windows. The
evaluation is conducted on MetaMask transactions collected from Ethereum and
Ethereum Sepolia. The Ethereum dataset contains 731 transactions, while the
Sepolia dataset contains 1,912 transactions. The observable window
$[T_\text{send},T_\text{receipt}]$, constructed from the identified
\textsc{Send} and \textsc{Receipt} timestamps, covers the confirmation time
of all evaluated transactions on both datasets. In comparison, TRAP's
$k$-block interval ($k=3$) covers 99.69\% and 99.84\% of the transactions on
Ethereum and Sepolia, respectively. Coverage is computed with a $\pm 1$~s tolerance to account for the
timestamp granularity mismatch between blockchain confirmation times,
which are recorded at one-second resolution, and the sub-second precision
of the observed $T_\text{send}$ and $T_\text{receipt}$ timestamps. The difference stems from the
information available to each approach: TRAP estimates the interval from the
post-confirmation query timestamp $T_q$, whereas the proposed method directly
observes both transaction submission and receipt events.

\begin{table}[t]
\centering
\caption{Coverage Comparison between Observable and Inferred Time Windows}
\label{tab:target_transactions}
\vspace{2pt}
\small
\begin{tabular}{lllll}
\toprule
\textbf{Blockchain} & \textbf{Wallet} & \textbf{Query Method}
& \textbf{Ours} & \textbf{TRAP} \\
\midrule
Ethereum & MetaMask & Periodic Q. 20s & 100\% & 99.69\% \\
Sepolia  & MetaMask & Periodic Q. 20s & 100\% & 99.84\% \\
\bottomrule
\end{tabular}
\end{table}

\subsubsection{End-to-End Attack Results}
\noindent\textbf{Multi-round intersection attack evaluation.}
Using the trained event-identification classifier
(\S~\ref{subsec:identification}) and the Send--Receipt pairing algorithm
(\S~\ref{subsec:pairing}), we evaluate the end-to-end attack against
Ethereum RPC users accessing the network through MetaMask. The evaluation
includes 2,613 transactions collected from 10 independent capture sessions,
with one session for each target, on the Ethereum Sepolia testnet between
March 13 and April 2, 2026. After processing all available rounds, strict intersection correctly
identified 9 out of 10 targets (90\%). For the remaining target, an
incorrect Send--Receipt pair caused the cumulative candidate set to
become empty. When we skipped rounds that would make the intersection
empty, all 10 targets were correctly identified by the end of
the third chronological round (\(m=3\)) and remained correctly
identified through the final round.
\begin{figure}[t]
\centering
 \includegraphics[width=\columnwidth]{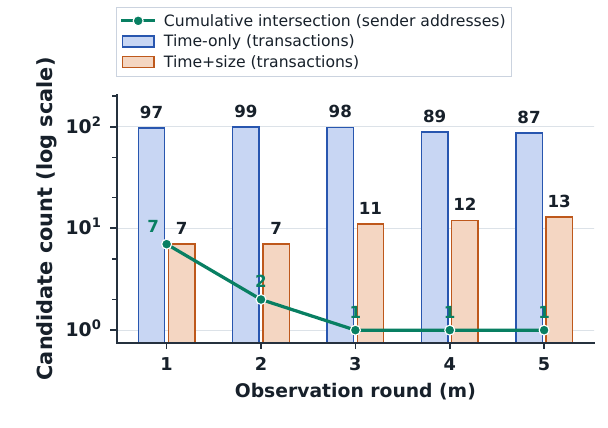}
\caption{Candidate-Set Evolution}
\label{eval:fig:end-to-end}
\end{figure}

Figure~\ref{eval:fig:end-to-end} compares candidate set evolution for one target under temporal filtering,
size-aware filtering, and multi-round intersection over $m=2$--$5$ rounds.
The intersection mechanism drives convergence: the candidate set shrinks
from two candidates at \(m=2\) to a unique candidate at \(m=3\) and remains
stable thereafter, demonstrating that our approach relies on accumulating
independent evidence across rounds rather than single round discrimination.

\noindent\textbf{Attack generality across different wallets.}
Table~\ref{tab:wallet_success} reports a numerical success rate
of 94.0\%, obtained from measurements of the Ethereum mainnet ledger under
the assumption of perfect event identification and pairing when $m=30$.
In the end-to-end evaluation on Sepolia, MetaMask identifies
9 of 10 targets (90.0\%) with 93.2\% pairing accuracy; the success rates
are 92.6\% for OKX Wallet and 93.8\% for Coinbase Wallet.
The results show that our attack generalizes across different Ethereum wallets with consistently high success rates. This is because the attack exploits information leakage from the RPC communication layer, which is shared by wallet applications regardless of their internal implementations. Although wallets differ in design and code transparency, they commonly rely on RPC services for blockchain interaction.

\begin{table}[htbp]
\centering
\small
\caption{Attack Success Rate across Different Wallets}
\vspace{2pt}
\label{tab:wallet_success}
\begin{tabular}{cccc}
\toprule
Wallet & Version & \makecell{Numerical\\Result} & \makecell{End-to-End\\Result} \\
\midrule
MetaMask        & 13.43.0 & \multirow{3}{*}{94.0\%} & 90.0\%\\
OKX Wallet      & 4.10.3 &  & 92.6\% \\
Coinbase Wallet & 3.145.0 &  & 93.8\% \\
\bottomrule
\end{tabular}
\end{table}

\section{Limitations}
\label{sec:limitations}

Our evaluation has several limitations that bound the scope of our
conclusions. While the results demonstrate the feasibility of
transaction-pattern-based deanonymization, their generalizability may be
affected by transaction diversity, real-world traffic conditions and dynamic
IP addresses and NAT.

\noindent\textbf{Transaction diversity.}
The transactions generated in our experiments are more homogeneous than
those produced by users in the wild, where transfers, approvals, swaps, and
other contract interactions may coexist within the same transaction
sequence. A broader transaction distribution may alter the resulting
transaction patterns, particularly through differences in serialized
transaction size. Evaluating this effect requires a larger and more
representative workload.

\noindent\textbf{Dynamic IP addresses and NAT.}
Our attack assumes that transactions observed over time can be associated
with the same monitored IP address. Dynamic IP changes may split a user's
transaction sequence across different addresses, reducing the number of
observations available for pattern construction. Conversely, NAT may cause
transactions from multiple users to share the same public IP, mixing their
observations and making it harder to associate the resulting traffic with a
single user's transaction pattern.

\noindent\textbf{Error accumulation across rounds.}
An identification or pairing error may omit the victim address from the
candidate set in a given round. Consequently, intersecting the candidate
sets across all rounds would exclude the victim address from the final
results. To mitigate this error-accumulation effect, the attacker could
retain addresses that appear in at least a specified number of rounds
rather than requiring them to appear in every round. A lower threshold
would tolerate more identification or pairing errors.

\noindent\textbf{Generalization to network environments with severe latency and jitter.}
Although latency and jitter do not alter packet lengths or directions, they can change packet inter-arrival times. Because our traffic datasets are collected from interactions between real-world wallet applications and RPC services, they inherently reflect normal network latency and jitter. Under severe network conditions, however, substantial timing variations may cause the identification model to miss transaction events, resulting in incorrect \textsc{Send}-\textsc{Receipt} pairing and ultimately reducing attack effectiveness. Our evaluation is limited to normal network conditions; therefore, its results may not generalize to scenarios involving severe latency or jitter.

\noindent\textbf{Effect of HTTP/2 multiplexing.}
HTTP/2 multiplexing can interleave concurrent RPC calls and alter packet-sequence features. In \S6.2.2, event-identification recall differed by only 0.02 percentage points between the complete dataset and the dataset excluding interleaved traffic.
Moreover, the identified \textsc{Send} and \textsc{Receipt} timestamps are approximately matched with on-chain transaction patterns. Because this matching tolerates timing variations and does not require adjacent request-response packets, HTTP/2 multiplexing has little effect on the following pairing and matching phases.

\noindent\textbf{Evaluation scale and scope.}
Our end-to-end evaluation involves a small number of victim users operating under normal network conditions; transaction patterns under heavy network load are beyond its scope. Moreover, our evaluation is limited to the Ethereum network.

%% file: Discussion.tex
\section{Discussion on Defenses}

Wallets and RPC providers could mitigate our attack by obscuring the size and timing features exposed by encrypted RPC traffic. (i) Packet padding could obscure size-based features, making it more difficult to infer transaction events from the lengths of RPC requests and responses. However, it would introduce additional bandwidth overhead, particularly for short RPC messages. (ii) Introducing random delays into transaction-related RPC traffic could obscure timing features and reduce the accuracy of the inferred confirmation-time window, at the cost of delayed transaction submission or confirmation feedback. (iii) Wallets could generate dummy traffic to conceal genuine communication patterns, such as the number and frequency of real messages, thereby making transaction-related events more difficult to identify in encrypted traffic. This approach would also incur additional traffic overhead. We leave the evaluation of these defenses to future work.

%% file: Conclusion.tex
\section{Conclusion}

In this paper, we investigated the privacy risks introduced by blockchain
RPC services and showed that encrypted RPC traffic can reveal transaction
patterns associated with a monitored user. Rather than reasoning from
individual transactions in isolation, our approach considers a transaction
sequence observed over time and uses the accumulated pattern to distinguish
the target from non-target pseudonyms.

We presented a passive deanonymization framework that derives transaction
patterns from encrypted RPC traffic and maps them to public ledger activity.
Temporal information provides the basic correspondence between network-side
observations and on-chain inclusion, while transaction size adds
transaction-specific information that helps resolve candidates with similar
timing. This pattern-based mapping avoids transaction-rate filtering and
therefore remains applicable to active users.

Our analytical and experimental results demonstrate that the resulting
transaction patterns can effectively narrow candidate pseudonyms across
multiple observations, achieving high deanonymization success across normal,
active, and mixed target populations. These findings expose a broader
privacy risk in RPC-based blockchain access and motivate defenses that
reduce transaction-level information leakage from encrypted RPC traffic.

\section*{Ethical Considerations}
\label{sec:ethics}
This work studies a passive, network-level deanonymization attack that
links a blockchain RPC user's IP address to its on-chain pseudonym. We
designed our experiments to minimize potential harm and followed the
ethical principles outlined in the Menlo Report~\cite{menlo2012}.

\noindent\textbf{Data Sources.}
All network traffic used in our evaluation was generated by automated
wallet clients under our control using transactions funded with our own
assets, and involved no data from third-party or unaware users. The ledger
measurement study relied solely on publicly available blockchain records
and did not involve monitoring live traffic or inferring information beyond
what is publicly disclosed on-chain.

\noindent\textbf{Passive Adversary.}
The attack
only observes encrypted traffic metadata and never injects, delays, or
modifies network traffic. Our experiments generated only normal
transaction traffic from our own wallets and introduced no additional
probing or interference to RPC services or blockchain networks.

\noindent\textbf{Responsible Disclosure.}
We will follow a coordinated disclosure process and notify affected wallet
and RPC providers before public release, allowing them to evaluate and
develop appropriate mitigations.